\RequirePackage[T1]{fontenc}
\documentclass[conference]{IEEEtran}
\IEEEoverridecommandlockouts
\usepackage{cite}
\usepackage{amsmath,amssymb,amsfonts}
\usepackage{algorithmic}
\usepackage{float}
\floatstyle{ruled}
\newfloat{algorithm}{t}{loa}
\floatname{algorithm}{Algorithm}
\usepackage{graphicx}
\usepackage{textcomp}
\usepackage{xcolor}
\usepackage{url}
\usepackage{acronym}
\newacro{MoE}{Mixture-of-Experts}
\newacro{TTFT}{time-to-first-token}
\newacro{TPOT}{time-per-output-token}
\newacro{E2E}{end-to-end}
\newacro{SM}{streaming multiprocessor}
\newacro{MAC}{multiply-and-accumulate}
\newacro{MH}{multi-head}
\newacro{pp}{percentage points}
\usepackage{cleveref}
\crefname{figure}{fig.}{figs.}
\Crefname{Figure}{Fig.}{Figs.}

\title{ExpertFetch: An Autonomous Engine for Predictive Prefetching and Deterministic Caching in LLMs}
\author{
    \IEEEauthorblockN{
        Abhishek Tyagi, Bharadwaj Veeravalli, and Xuanyao Fong
    }
    \IEEEauthorblockA{
        Department of Electrical and Computer Engineering\\
        National University of Singapore, Singapore
    }
}

\begin{document}
\maketitle
\begin{abstract}
\ac{MoE} models reduce inference computation through sparse expert activation, but loading expert-weights remains a performance bottleneck.
Small expert footprints and predictable routing create an opportunity to prefetch weights into on-chip caches before execution.
Yet existing software prefetching primarily targets CPU--GPU transfers, leaving this on-chip opportunity under-exploited.
We propose ExpertFetch, an autonomous caching unit alongside GPU L2 that coordinates expert prediction, prefetching, and residency management.
A compact neural predictor anticipates future expert selections and supports online adaptation through near-memory computation.
A prefetch controller limits interference between prefetch traffic and memory accesses from executing inference kernels, while kernel metadata ensures that expert weights remain resident until the kernels finish and triggers cache-space reclamation upon completion.
Trace-driven simulations of real BurstGPT workloads show reductions in mean \ac{TTFT}, \ac{TPOT}, and \ac{E2E} latency of 29.4\%, 40.2\%, and 37.5\%, respectively.
\end{abstract}

\section{Introduction}
\label{sec:introduction}

\Acf{MoE} models increase language-model capacity by replacing dense feed-forward layers with multiple expert networks and activating only a few for each token~\cite{qwen3-report}.
This sparsity reduces computation, but the complete collection of expert weights remains
far larger than on-chip storage and thus, requires repeated fetches from off-chip memory.
For example, DeepSeek-V3 selects eight out of 256 experts per token, totaling approximately 22.5\,GB in BF16~\cite{deepseek-v3-report}.
Varying selections across layers and tokens can limit cache reuse, making repeated high-bandwidth memory (HBM) fetches a bottleneck to faster inference.

\begin{figure}[t]
  \centering
  \includegraphics[width=\columnwidth]{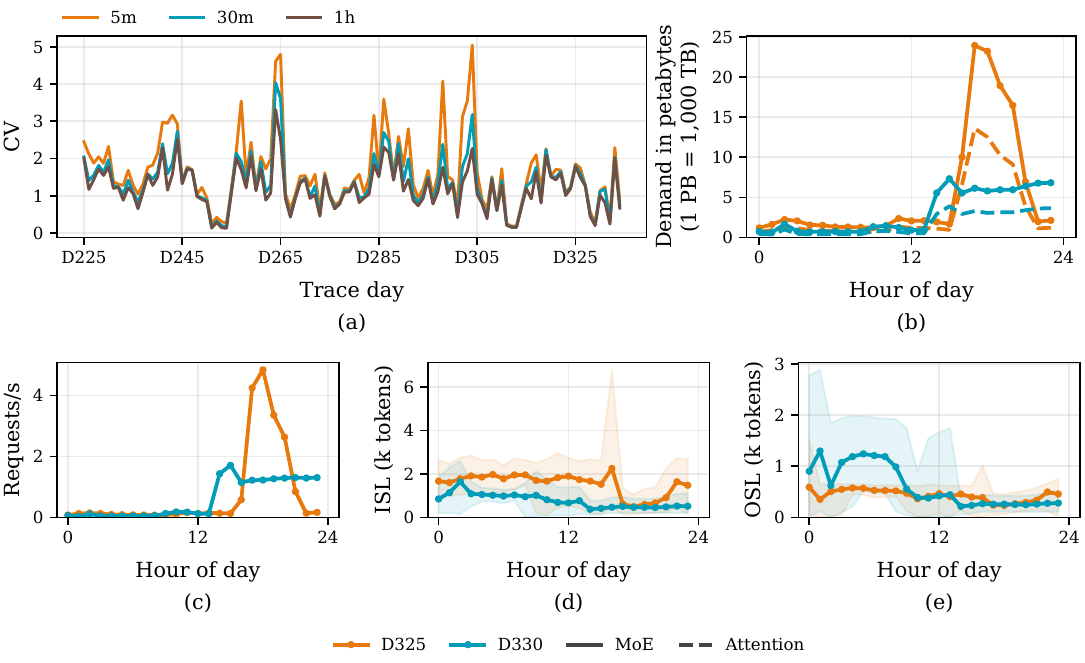}
  \vspace{-22pt}
  \caption{BurstGPT variability: (a) daily arrival-rate coefficient of variation (CV); (b) Qwen3-30B-A3B-FP8's
  estimated bytes accessed for MoE weights (solid) and attention weights
  plus key/value (KV) reads/writes (dashed), counting each token/query separately before
  reuse and assigning each request to its arrival hour;
  (c) hourly request rate on D325/D330, at the 91st/44th percentiles of hourly
  CV across 231 days; (d,e) mean input sequence length (ISL) and output sequence length (OSL)
  with 10th--90th percentile bands.}
  \label{fig:bg-trace}
  \vspace{-14pt}
\end{figure}

BurstGPT traces show that changing request rates and sequence lengths create substantial, time-varying memory demand~\cite{burstgpt}.
\Cref{fig:bg-trace} shows 23.95\,PB of expert-weight accesses before reuse for requests arriving in the busiest hour of D325.
Actual HBM traffic depends on batching, expert sharing, and cache residency.
Fetching weights on demand exposes inference to H100 PCIe's slower HBM path, rated at 2\,TB/s~\cite{h100-pcie-product-brief}, while our measured on-chip L2 cache reads reach nearly 7\,TB/s.
Caching small experts enables this higher bandwidth, with expert sizes below 10\,MB in models such as Qwen3-30B-A3B at FP8 or BF16 precision~\cite{qwen3-expert-config}.
Moreover, on-chip cache capacities are expanding.
A MI300X GPU provides 256\,MB of last-level cache~\cite{mi300x-cache}, while Xeon 6980P and EPYC 9684X CPUs provide 504\,MB and 1,152\,MB of aggregate cache, respectively~\cite{xeon-6980p-cache,epyc-9684x-cache}.
Thus, small expert sizes and large cache capacity create an opportunity to prefetch experts and serve them at higher on-chip bandwidth.

Prior approaches predict experts for software-managed CPU DRAM--GPU HBM transfers~\cite{promoe,expertflow}, target specialized architectures for on-chip caching~\cite{stmoe,cardan}, or use software prefetching that can contend with inference~\cite{ascend-weight-prefetch}.
These approaches do not provide an integrated solution for predictive expert caching on modern GPUs.
Such a solution requires fast prediction, transfers that follow current memory traffic, and deterministic retention through consumer completion while preserving the GPU's general-purpose execution machinery.
However, modern GPU caches can evict prefetched or still-needed weights~\cite{cuda-l2-control}. 
Prediction and prefetch kernels also compete for GPU execution resources, and early HBM reads can delay ongoing inference even when average bandwidth utilization is low.
\Cref{sec:motivating-example} discusses these pitfalls.

We propose ExpertFetch, an autonomous unit alongside GPU L2 that coordinates these functions.
A shared neural predictor exploits structured expert relationships~\cite{patterns-chaos} through a common network across layers to reduce storage, with dedicated compute independent of inference's \acp{SM} for prediction and on-the-fly retraining to maintain prediction quality.
An explicitly managed expert store uses kernel metadata to retain weights until their consumers complete and reclaim space thereafter.
A non-invasive prefetch controller monitors cache and HBM traffic to schedule expert transfers around ongoing inference.
Thus, specialized expert management is enabled while preserving the GPU's general-purpose execution model.
Our contributions are:
\begin{itemize}
\item A shared predictor with close to 1\,MB of weights, on-the-fly retraining, and 82.5\% recall.
Its single-shot mode requires up to 92$\times$ less modeled matrix-computation time than our baselines.
\item Combining prefetch that is aware of ongoing inference traffic with GPU-metadata-guided deterministic residency, reducing modeled two-layer execution time by up to 17.5\% versus the baseline, and prefetch-induced delay from 3.74\,ms to 0.4\,$\mu$s under concentrated traffic.
\item An ExpertFetch RTL prototype simulated with Verilator and Ramulator's HBM2e-like timing model, using a C++ driver to model GPU activity from activation and routing traces recorded during actual GPU execution.
On BurstGPT, mean \ac{TTFT}, \ac{TPOT}, and \ac{E2E} latency are reduced up to 29.4\%, 40.2\%, and 37.5\%, respectively.
\end{itemize}

\section{Motivating Example}
\label{sec:motivating-example}
\newcommand{\MotANormal}{214.85}
\newcommand{\MotABulk}{288.86}
\newcommand{\MotAttnNormal}{56.80}
\newcommand{\MotAttnNoHint}{57.44}
\newcommand{\MotAttnBulk}{57.76}
\newcommand{\MotAttnPaced}{63.07}
\newcommand{\MotBNormal}{214.24}
\newcommand{\MotBBulk}{216.22}
\newcommand{\MotChainNormal}{495.14}
\newcommand{\MotChainBulk}{575.30}
\newcommand{\MotChainPaced}{575.55}
\newcommand{\MotJoinPaced}{643.20}

\begin{figure}[!t]
\centering
\setlength{\abovecaptionskip}{2pt}
\setlength{\belowcaptionskip}{0pt}
\includegraphics[width=\columnwidth]{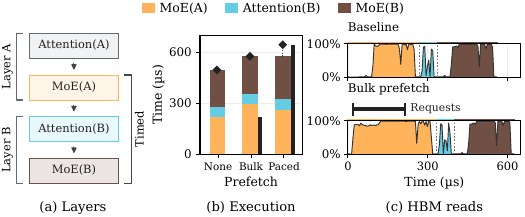}
\vspace{-16pt}
\caption{Four tokens select eight distinct experts each for 288\,MiB of
BF16 weights per layer. Context is 1024 and L2 capacity is 50\,MiB.
(a) Schematic layer sequence with timed stages bracketed.
(b) Inference and prefetch request execution. Diamonds mark completion of
both. (c) HBM reads sampled every 5\,$\mu$s in separate profiled runs.
Black bars mark when request is issued.}
\label{fig:motivation-b4}
\label{fig:motivation-b4-hbm}
\vspace{-12pt}
\end{figure}

\Cref{fig:motivation-b4} shows attention and \ac{MoE} computation for four
tokens passing through layers A and B of Qwen3-30B-A3B~\cite{qwen3-report}
on an H100 GPU.
Predicting B's experts from A's attention output enables fetching their weights during MoE(A) and Attention(B) to hide HBM access delays.

\noindent\textbf{Prediction must be early and inexpensive.}
ProMoE~\cite{promoe} predicts separately for each target layer as inference advances.
Repeated prediction limits preparation time and competes with inference.
Running our GPU implementation of ProMoE during inference slows
MoE(A) by 2.5\% and Attention(B) by 21.5\% for four tokens.

Furthermore, these compact predictors have limited capacity to learn input patterns and must therefore adapt as inputs change.

\noindent\textbf{Low SM overhead does not give control over HBM reads.}
Software prefetching similarly occupies threads and registers on SMs needed by inference~\cite{nvidia-software-prefetch}.
Among the mechanisms tested, NVIDIA's SM90 bulk L2 prefetch instruction~\cite{ptx-prefetch} adds less than 5\% attention overhead in a separate cached data test.
Even this mechanism gives software no control over when HBM services reads or makes weights available in L2 cache.

\Cref{fig:motivation-b4} compares a baseline without prefetching against two schedules that request B's weights from MoE(A)'s start.
\emph{Bulk prefetch} issues requests continuously but slows MoE(A) by 34.5\%.
\emph{Paced prefetch} limits requests to 512\,GB/s and lowers MoE(A)'s overhead to 18.9\% but slows Attention(B) by 11.0\% and MoE(B) by 14.1\%.
The paced schedule cannot load B's expert weights in time for execution.
Thus, current memory traffic must be tracked to fetch each expert before use.

\noindent\textbf{L2 priority does not track expert lifetimes.}
CUDA persistence prioritizes retention without tracking consumers and competing windows can evict one another~\cite{cuda-l2-control}.
In a smaller test, A's expert weights occupy 36\,MiB and B's occupy another 36\,MiB.
Their combined 72\,MiB exceeds the 50\,MiB L2.
Loading B's weights increases A's time from 30.66\,$\mu$s to 38.78\,$\mu$s.
Prioritizing A's gate/up weights reduces it to 33.47\,$\mu$s but increases B's from 30.43\,$\mu$s to 35.55\,$\mu$s.
Therefore, retention must protect active consumers as future weights arrive.

\begin{figure}[!t]
\centering
\setlength{\abovecaptionskip}{0pt}
\includegraphics[width=\columnwidth]{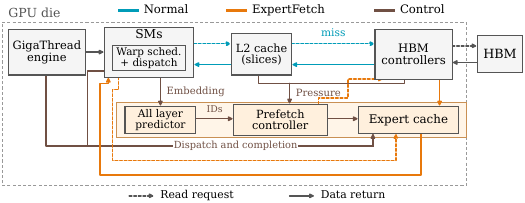}
\vspace{-16pt}
\caption{Proposed ExpertFetch beside a simplified H100~\cite{h100-architecture}.
Brown connections carry observed GPU activity. L1 cache and interconnects are omitted.}
\label{fig:expertfetch-read-paths}
\vspace{-14pt}
\end{figure}

\noindent\textbf{Preparing experts with ExpertFetch.}
ExpertFetch uses spatial and temporal expert relationships~\cite{patterns-chaos} to predict B and later layers in one call (\Cref{fig:expertfetch-read-paths}).
Dedicated compute on the unit supports prediction and online updates without occupying the SMs running inference requests.
The prefetch controller observes L2 requests and HBM controller queues alongside outstanding reads, starting new reads when memory traffic permits and withholding them as demand rises.
Returned weights enter the expert cache.
The controller could use GigaThread dispatch~\cite{h100-architecture} observations and  completion information from SM execution as consumer-lifetime hints.
Together with metadata linking kernels to expert weights, these hints could guide cache retention and reclamation while preserving existing GPU scheduling.

Prior work improves performance by modifying DRAM scheduling~\cite{padc-micro08,sms-isca12,bliss-iccd14} or rescheduling kernel warps within GPU compute units~\cite{orchestrated-isca13,caps-ipdps18}.
ExpertFetch instead sits beside L2 cache as a self contained unit with its own prediction and storage while preserving DRAM scheduling and SM work management.
Normal GPU accesses add only an expert cache lookup (\Cref{fig:expertfetch-read-paths}). Integration therefore adds observation signals and cache lookup and data return connections.

\section{Methodology}
\label{sec:methodology}
\subsection{Shared Expert Predictors (SEPs)}
\label{subsec:shared-expert-predictors}
\begin{figure}[t]
  \centering
  \includegraphics[width=\columnwidth]{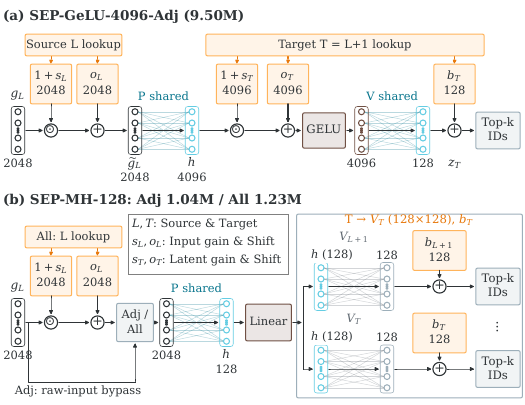}
  \vspace{-24pt}
  \caption{SEP networks instantiated for Qwen3-30B-A3B, with 2,048 input
  values and 128 experts per layer. The dimensions can be adjusted and the
  predictors retrained for other \ac{MoE} models.
  P is the shared input projection. V is GELU's
  shared expert map. The \ac{MH} design uses a separate head for each target layer.
  g, h, z denote input, intermediate values and expert scores.
  Dashed orange arrows select vectors by layer ID.
  M denotes million parameters.}
  \label{fig:sep-architectures}
  \vspace{-2pt}
\end{figure}

We develop shared expert predictors (SEP), a family of neural networks that forecast expert selections (\Cref{fig:sep-architectures}).
Their design follows two requirements established in~\Cref{sec:motivating-example}.
First, one predictor instance must serve all layers to limit weight storage.
Second, the predictor must predict not only the next adjacent layer but multiple future layers to provide more time to schedule prefetches.

SEP uses the token representation $g_L(t)$ at the FFN router input, after attention and residual addition~\cite{dart-drift}.
$L$ identifies the source layer and $t$ is the decode step.
SEP ranks the experts for each requested layer and returns the top 8 or 16 IDs.

\noindent\textbf{SEP-GeLU with layer conditioning.}
Source layer $L$ selects learned scaling and offset vectors $s_L,o_L$ to condition the input before the shared projection $P$.
\begin{equation}
 \widetilde g_L=(1+s_L)\odot g_L+o_L,\qquad h=P\widetilde g_L.
\end{equation}
Scaling and offsets account for differences between source layers.
$P$ combines the adjusted inputs into predictive features $h$, which is computed once for all target layers without reconstructing their inputs.

For target layer $T$, a separate table provides $s_T,o_T$ to specialize $h$.
GELU~\cite{gelu} captures nonlinear relationships between these features and the expert scores produced by the shared output matrix $V$.
\begin{equation}
 z_T=V\,\mathrm{GELU}\big((1+s_T)\odot h+o_T\big)+b_T.
\end{equation}
Bias vector $b_T$ provides an input independent preference for each expert at target layer $T$.
$P$ and $V$ are shared, while conditioning vectors and biases vary by layer.
SEP-GeLU uses 4,096 hidden values and 9.50M parameters.
SEP-Lin retains this structure with 1,000 hidden values and identity activation, reducing the parameter count to 2.47M.

\noindent\textbf{SEP-Multi Head networks.}
Even with the output of $P$ cached, SEP-GeLU repeats conditioning, activation, and output projection for each target layer.
Evaluating layers individually repeats launches.
\Ac{MH} networks share a projection to 128 values and use one output head per target layer, allowing parallel computation of expert scores $z_T=V_T h+b_T$.
Each head is specialized for its target layer and thus, does not need separate hidden scaling or GELU.
This reduces the overall parameter count.
Depending on the required operating mode, SEP-MH predicts all future layers in one invocation or evaluates only the next layer's head.

\noindent\textbf{Adjacent and one shot use.}
We train against the frozen model's router distributions on WikiText~\cite{wikitext}, minimizing KL divergence.
In SEP-MH-128, 128 denotes the shared intermediate width.
SEP-MH-128-Adj trains only $L\!\rightarrow\!L+1$, with 47 heads and 1.04M parameters.
Each head receives the previous layer's embedding, so we omit source scaling and offsets.
SEP-MH-128-All trains from any source layer to all target layers.
Source scaling and offsets $s_L,o_L$ adapt the input before $P$ computes shared predictive features for the target layer heads (1.23M total parameters).
SEP-GeLU and SEP-Lin also learn prediction across layers, with extra training to focus on adjacent accuracy.
Decode prediction uses a separate MH checkpoint trained on consecutive tokens within each seq-uence.
For every source layer $L$ and target layer $T$, we pair $g_L(t)$ with the router distribution at layer $T$ for token $t+1$.

\subsection{Predictor Hardware}
\label{subsec:predictor-rtl}
\begin{figure}[!t]
  \vspace{-10pt}
  \centering
  \includegraphics[width=\columnwidth]{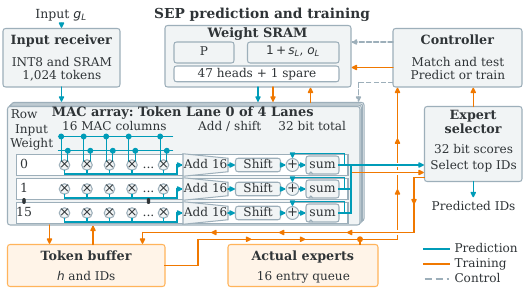}
  \vspace{-18pt}
  \caption{SEP hardware with teal prediction and solid orange training paths.
  Only \emph{Lane 0} is expanded. Rails show inputs and weights, clock marks identify
  stored totals, and dots omit repeated MACs.
  The shared \emph{row shifters} and \emph{row adders} perform source adjustment, conversion and training.
  Between prediction batches, \emph{Lane 0} rechecks errors and tests the spare using the \emph{MAC array}.
  During training, shifts set the correction size, and adders update output weights and biases
  by adding for missed experts and subtracting for extra selections.
  The \emph{Input receiver} and \emph{row shifters} quantize inputs and $h$ to 8 bits using power of two scales.
  Biases, offsets and converted totals use 32 bits with 16 fractional bits.
  Output weights use 16 bits in \emph{Weight SRAM} to preserve small corrections and round to 8 bits on read,
  avoiding a second weight array.}
  \label{fig:predictor-rtl}
  \vspace{-16pt}
\end{figure}

\Cref{fig:predictor-rtl} shows the architecture of the SEP, consisting of prediction and training datapaths.

\noindent\textbf{Forward Prediction (\textcolor[HTML]{009CB8}{\ensuremath{\pmb{\rightarrow}}}):}
Teal arrows show forward prediction. The \emph{Input receiver} $g_L$, and the \emph{\ac{MAC} array} reads parameters from \emph{Weight SRAM} to apply source adjustment and compute h using P.
It then evaluates the selected target heads, and the \emph{Expert selector} returns their top expert IDs. 
Each weight read feeds four parallel paths called \emph{token lanes}.
Each lane handles one token using 16 rows of 16 MACs with 8 bit operands. Each row adds 16 products to its own 32 bit total per compute clock. Together, the four lanes perform 1,024 MACs per compute clock.

\noindent\textbf{Training with actual experts (\textcolor[HTML]{F07800}{\ensuremath{\pmb{\rightarrow}}}):}
Orange arrows show adaptation using the experts selected during inference.
The \emph{Controller} matches this feedback to $h$ and predictions saved in the \emph{Token buffer}.
Between prediction batches, the same \emph{MAC array} rechecks errors and corrects
only the reported layer's $V_T$ and $b_T$.
$P$ and source coefficients remain fixed.

\noindent\textbf{Testing before use.}
All target heads in \emph{Weight SRAM} share one spare matrix.
Training tests corrections in this spare using the saved example and activates them
only if missed experts do not increase.
After an accepted update, the old active matrix becomes the spare for the next update.

\newcommand{\efpatharrow}[1]{\textcolor[HTML]{#1}{\ensuremath{\pmb{\rightarrow}}}}
\subsection{ExpertFetch RTL Unit}
\label{sec:expertfetch-prototype}
\begin{figure}[t]
  \centering
  \includegraphics[width=\columnwidth]{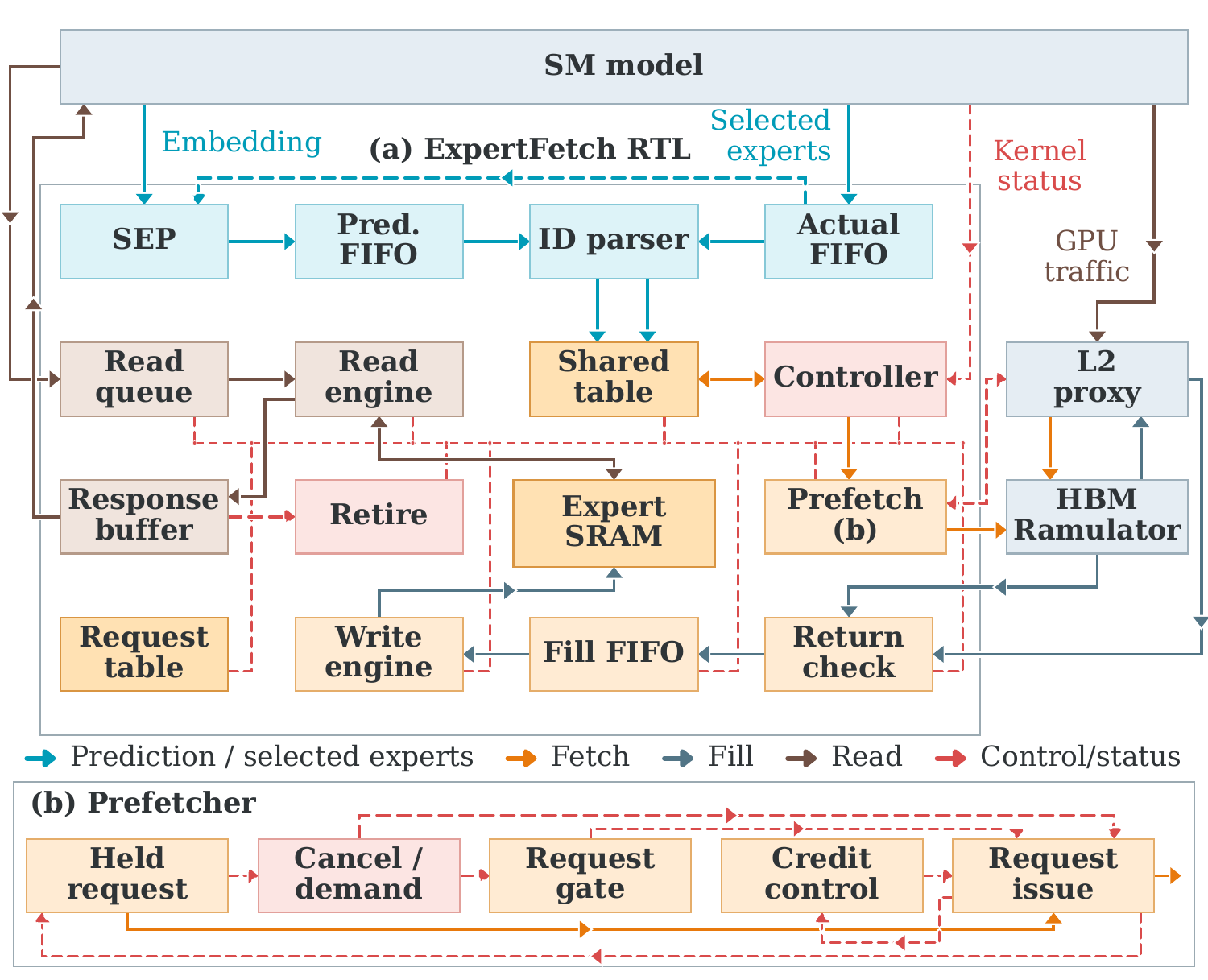}
  \vspace{-22pt}
  \caption{(a) ExpertFetch unit (b) \emph{Prefetcher}.
Colored arrows show data paths.
Red rails group control and status signals.}
  \label{fig:expertfetch-macro}
  \vspace{-14pt}
\end{figure}

\Cref{fig:expertfetch-macro} presents the complete ExpertFetch unit, comprising the \emph{SEP predictor}, \emph{Expert SRAM} and \emph{Prefetcher}.
We model the unit in RTL, compile it with Verilator and run it alongside Ramulator for H100 PCIe HBM2e timing~\cite{h100-architecture}.
C++ models represent the surrounding GPU.
The \emph{SM model} supplies attention output embeddings, selected expert IDs and SM requests, while the \emph{L2 proxy} tracks cached lines and lets SM and ExpertFetch requests for the same data share one pending HBM read.
Workloads use captured GPU activations and expert selections, with memory traffic reconstructed from GPU measurements.
Expert cache hits and misses use the measured L2 hit and L2 miss read times, respectively.
CACTI SRAM models and geometrically scaled mapped logic give area estimates of $15.81$\,mm$^2$ excluding \emph{Expert SRAM} and $445.84$\,mm$^2$ including $256$\,MiB at $22$\,nm, with scaled $4$\,nm projections of $0.523$\,mm$^2$ and $14.74$\,mm$^2$, respectively.

\noindent\textbf{Predictions and actual selections (\efpatharrow{009CB8}):}
The \emph{SEP predictor} maps token embeddings to expert IDs.
The \emph{Prediction FIFO} buffers these IDs for the \emph{Controller}, while the \emph{Actual FIFO} holds the selected expert IDs as they arrive.
Each FIFO has eight entries. Both feed the \emph{ID parser}, which processes each expert's three weight matrices (gate, up and down) separately.

The \emph{Shared table} has $18{,}432$ records covering all $48$ layer IDs, $128$ experts per layer and three weight matrices per expert.
It tracks up to $32$ tokens across all selected target layers.
Each record identifies a layer, expert and weight matrix, with separate token lists for predictions and actual selections.
Weights are fetched in 32 byte blocks, whose status is tracked as missing, being fetched or ready in \emph{Expert SRAM}.
Tokens needing the same expert share its record, stored weights and pending fetches. Selected experts missed by the \emph{SEP predictor} are also fetched.

\noindent\textbf{Fetching weights (\efpatharrow{E8790C}):}
The \emph{Controller} uses the \emph{Shared table} to reserve space in \emph{Expert SRAM} and select missing data to fetch.
Reads requested by SMs have priority.
Otherwise, it processes pending weight matrices in arrival order.
It sends a request for $32$ bytes to the \emph{Prefetcher} shown in \Cref{fig:expertfetch-macro}(b).


The \emph{Held request} block retains one request until the memory interface accepts it.
Once all tokens report their selections for a layer, \emph{Cancel/demand} drops unaccepted prefetches for experts no token selected.
It also gives waiting SM reads priority over held prefetches.
The \emph{Request gate} controls submission of prefetch requests to the HBM controller's request queue.

Building on interference aware prefetch control~\cite{hpac-micro09}, we propose two policies for submitting prefetch requests to HBM queues: \textit{HBM-Channel32} and \textit{Inf-Adaptive}.
Both polocies are described in \Cref{alg:prefetch-admission}.
\begin{algorithm}[t]
\caption{ExpertFetch request submission to HBM queues}
\label{alg:prefetch-admission}
\footnotesize
\noindent Prefetch's address selects HBM channel $c$.
Its controller's combined read/write queue capacity is $C_{c}=64$.
$N_{c}=$ SM requests waiting to enter these queues or complete after entry, $P_c=$ accepted prefetches awaiting completion.
Base allowance $B_c$ starts at $16$ outstanding prefetch requests per HBM channel, capped by $U=64$ (Qwen) or $32$ (Phi).
\begin{algorithmic}[1]
\FORALL{HBM channels $c$, every $250$ ns}
    \FORALL{SM read/write types with completions in the last $250$ ns}
        \STATE $m\gets$ mean arrival-to-completion latency for this type
        \STATE $L\gets m$ if unset, otherwise $0.25m+0.75L$
        \STATE $R\gets L$ if prefetching has not started or $R$ is unset
    \ENDFOR
    \STATE \textbf{continue} to next channel if prefetching has not started
    \IF{$N_c>C_c$ \OR ($N_c>0$ \AND any updated $L>4R$)}
        \STATE $B_c\gets\max(1,\,0.7B_c)$ \hfill // 30\% backoff
    \ELSIF{$N_c<0.75C_c$}
        \STATE $B_c\gets\min(U,\,B_c+4)$ \hfill // Gradual recovery
    \ENDIF
\ENDFOR
\STATE \textbf{For each prefetch $r$ to HBM channel $c$}
\STATE $\mathrm{allow}\gets(P_c<\lfloor B_c\rfloor)$ \hfill // Inf-Adaptive
\IF{policy is HBM-Channel32}
    \STATE $\mathrm{allow}\gets(N_c\leq0.5C_c)\land(P_c<3\lfloor B_c\rfloor)$
\ENDIF
\STATE Submit $r$ if $\mathrm{allow}$ and request/return buffers have space.
Mark sent on acceptance, otherwise retry.
\end{algorithmic}
\noindent Store smoothed latency $L$ and baseline $R$ per HBM channel and
read/write type.
\end{algorithm}

\emph{Credit control} limits requests awaiting returns and reserves enough
space in the \emph{Fill FIFO} for their data. The baseline permits
$2{,}048$ outstanding prefetch requests of $32$ bytes each.
Each accepted request occupies one entry in the \emph{Request table} until its
returned data is processed.
\emph{Request issue} submits the eligible request to the memory interface.
Only acceptance marks it as sent. Rejection leaves it pending for retry.

\noindent\textbf{Filling the \emph{Expert SRAM} (\efpatharrow{527586}):}
The \emph{Return check} uses the \emph{Request table} to match incoming data to a
live request and reject stale or duplicate returns. The \emph{Fill FIFO} buffers up to
$2{,}048$ returns until the \emph{Write engine} stores their data in
\emph{Expert SRAM}. Only then does the
\emph{Shared table} mark that block as ready to read. Blocks already written can be
read while the remaining blocks are still arriving.
The baseline uses $256$~MiB of \emph{Expert SRAM}, with one synchronous read
port and one write port. This capacity includes $64$~KiB reserved for demand
returns when resident experts are still in use.

\noindent\textbf{Serving SM reads (\efpatharrow{705044}):}
The \emph{Read queue} holds tagged requests from the \emph{SM model}.
The \emph{Read engine} waits for confirmed selections and readable weights before accessing \emph{Expert SRAM}.
Reads stay ordered within each token's weight matrix.
The \emph{Response buffer} holds tagged data until accepted.
Tokens sharing weights receive separate responses.

\noindent\textbf{Cancellation, retirement and control (\efpatharrow{D94B4B}):}
After all tokens report their selections for a layer, the \emph{Controller} cancels unused predictions.
Unaccepted requests stop, while accepted requests finish and discard unneeded data.
\emph{Retire} frees regular \emph{Expert SRAM} slots after all users receive their weights and fills, writes, reads and responses finish.
Eviction needs no writeback.
The intended kernel status path reports expert dispatch and completion from the \emph{SM model} to the \emph{Controller}.

\section{Results and Discussion}
\label{sec:results}
We evaluate the ExpertFetch RTL with Verilator, Ramulator for HBM2e timing, and C++ models of the L2 cache and SM compute subsystem, as described in \Cref{sec:expertfetch-prototype}.
We first examine predictor accuracy, training and precision, then hardware cost and memory behavior for Qwen3-30B-A3B and Phi-3.5-MoE, and finally \ac{E2E} latency and energy projections using BurstGPT request traces from Azure OpenAI services~\cite{burstgpt}.

\subsection{Trained Predictor}
\label{subsec:trained-predictor}

\Cref{fig:sep-layer-recall}(a) reports recall@8, the fraction of our eight predictions matching the actual experts.
Displayed layers in \Cref{fig:sep-layer-recall}(a,b) favor SEP over the best baseline.
Text reports means over all evaluated layers.
SEP-GeLU reaches 91.31\%, within 0.6~\ac{pp} of SpecPrefetch~\cite{specprefetch} and ProMoE~\cite{promoe} adaptations.
SEP-Lin and SEP-MH-Adj achieve 87.69\% and 85.52\% with 2.47M and 1.04M parameters, respectively.
SEP-MH-All combines one shot forecasts for 44 later layers from L3 at 71.72\% recall with subsequent adjacent refinement at 82.54\%, within 3\,pp of SEP-MH-Adj.
SEP approaches baseline adjacent accuracy with fewer stored parameters than ProMoE and SpecPrefetch, and SEP-Lin remains competitive without GELU.
This suggests our SEP family of compact networks captures recurring joint selections among 128 experts per layer, consistent with previously observed temporal and spatial correlations~\cite{patterns-chaos}.

\ifdefined\PredictorInline\else
  \begin{figure}[t]
  \centering
  {\fontsize{6.2}{7}\selectfont (a) Current token\par}\vspace{2pt}
  \includegraphics[width=\columnwidth]{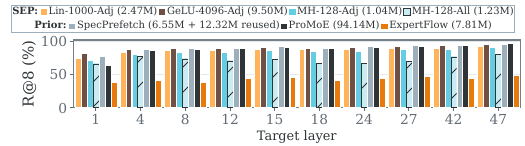}\par\vspace{-1pt}
  \includegraphics[width=\columnwidth]{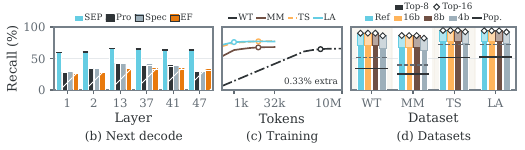}
  \input{sections/results/predictor_row_caption}
\end{figure}

\fi

\noindent\textbf{Next decode prediction.}
SEP-MH-All learns later layers for token $t$ and earlier or same layers for $t+1$.
Separate next token fine-tuning gives 64.09\% recall@8 from L47.
Validation fixes one source layer per target layer.
The 7 selected sources, L37 through L43, yield 66.40\% (\Cref{fig:next-decode-recall}(b)), versus 49.79\% for baseline forecast reuse.
Ticks show test-selected maxima.

\noindent\textbf{Training and adaptation.}
By isolating each layer's output parameters, the \ac{MH} design lets SEP hardware update heads individually with fixed shared weights.
Full predictor adaptation from WikiText to MMLU~\cite{mmlu}, TinyStories~\cite{tinystories} or LAMBADA~\cite{lambada} improves recall by 5.36\,pp--14.73\,pp using only 0.33\% of base training presentations (\Cref{fig:predictor-summary}(c,d)).

\noindent\textbf{Precision and candidate budget.}
At 16 and 8 bits, Top-8 recall changes by $\leq 0.02$\,pp.
We exclude 4 bit because it loses 3.35\,pp--5.28\,pp (\Cref{fig:predictor-summary}(d)).
Thus, SEP-MH-All combines a compact parameter footprint with one shot forecasts that open wider prefetch windows for all future layers from the start, allowing more candidates to be accommodated.
At 8 bits, Top-16 recall reaches 90.20\% (WikiText), 94.59\% (TinyStories), 93.98\% (LAMBADA) and 86.41\% (MMLU).

\subsection{Predictor Execution Cost}
\label{subsec:predictor-execution}
\begin{figure}[t]
  \centering
  \includegraphics[width=\columnwidth]{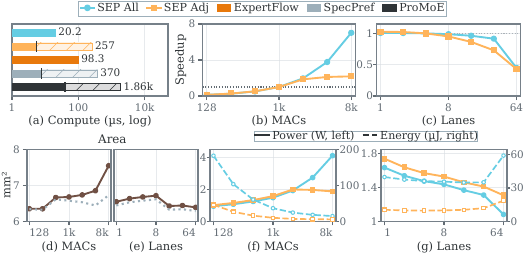}
  \vspace{-19pt}
  \caption{Predictor cost for 32 tokens at an assumed 1.593\,GHz.
  (a) Solid segments show one target layer for per layer predictors, with
  hatched extensions completing all 47.
  SEP-MH-ALL computes all 47 heads in one shot, so one invocation gives the full prediction.
  (b--g) Inference sweeps with speedup normalized to the 1,024 MAC,
  four token lane configuration in \Cref{subsec:predictor-rtl}.
  The MAC sweep keeps four lanes, while the lane sweep keeps 1,024 MACs.
  Solid area curves include SRAM and arithmetic, while dotted curves show SRAM alone.
  Power and energy use the left and right axes, respectively.}
  \label{fig:predictor-execution}
  \label{fig:sep-mac-sweep}
  \label{fig:sep-lane-sweep}
  \label{fig:predictor-design}
  \vspace{-14pt}
\end{figure}

\Cref{fig:predictor-execution}(a) compares matrix execution using the 1,024 \acp{MAC}, four-token lane budget of our RTL validated in Verilator.
SEP-MH-ALL predicts 47 heads in one invocation, giving estimated matrix speedups of 4.85$\times$, 18.28$\times$ and 91.95$\times$ over ExpertFlow, SpecPref and ProMoE, respectively.

The hardware ablation in \Cref{fig:predictor-execution}(b--g) motivates 1,024 \acp{MAC} and four-token lanes as a balance between performance and resource cost for SEP-MH-ALL and SEP-MH-Adj.
Increasing \acp{MAC} by 4$\times$ gives SEP-MH-ALL and SEP-MH-Adj 3.77$\times$ and 2.12$\times$ speedup, respectively, while area grows only 2.6\% since SRAM dominates.
Power rises from 1.47\,W to 2.73\,W for SEP-MH-ALL and from 1.57\,W to 1.96\,W for SEP-MH-Adj, but energy falls 51\% and 41\%, respectively.
At 1,024 \acp{MAC}, more lanes share weight reads but leave fewer \acp{MAC} per token.
At 32 lanes, power falls to 1.31\,W for SEP-MH-ALL and 1.41\,W for SEP-MH-Adj, while batch latencies rise to 26.87\,$\mu$s and 8.39\,$\mu$s.
At 64 lanes, half the lanes are idle and energy increases in both modes.

\subsection{HBM Fetch Scheduling}
\label{subsec:hbm-fetching}
We study the first two model layers in BF16 Qwen~\cite{qwen3-report} and Phi~\cite{phi35-moe-model}, with expert predictions available just after the first layer's attention computation.
Balanced and concentrated placement use 40 and 8 HBM channels, respectively.
We compare adapted PF-first and Inf-First~\cite{padc-micro08} and Inf-Reactive~\cite{hur-lin-micro06} baselines with our proposed mechanisms.

\begin{figure}[t]
\centering
\includegraphics[width=\linewidth]{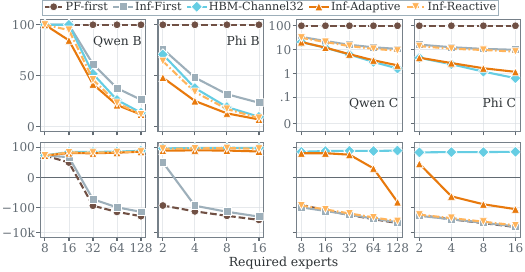}
\vspace{-22pt}
\caption{HBM fetch scheduling. Returned weight data (\%, top) and modeled
net time saved ($\mu$s, bottom) for balanced (B) and concentrated (C) placement.
Points average two alignments. Axes use signed logarithmic scales.}
\label{fig:hbm-fetching}
\vspace{-16pt}
\end{figure}

At maximum balanced demand (\Cref{fig:hbm-fetching}), PF-first returns all weights but loses 467\,$\mu$s (921\,$\mu$s) for Qwen (Phi) because of inference interference.
Inf-First reduces these losses to 211\,$\mu$s (506\,$\mu$s), but the request submission order alone cannot prevent
contention from accepted prefetches.
Inf-Reactive saves 44\,$\mu$s (74\,$\mu$s) but can resume before earlier requests drain.
HBM-Channel32 accounts for queued and outstanding traffic, increasing savings to 51\,$\mu$s (87\,$\mu$s) while returning only 13.6\% (9.6\%) of the target weights by the target MoE's entry.
Inf-Adaptive achieves 44\,$\mu$s (45\,$\mu$s).
Under concentrated placement at maximum demand, HBM-Channel32 retains 54\,$\mu$s (43\,$\mu$s) savings while all other policies lose time.
HBM-Channel32 gives the largest net latency savings at maximum demand under both placements.
All required weights must eventually arrive but they need not all be prefetched since early transfers must limit interference with ongoing inference.

\subsection{Trace-Driven Cache Opportunity}
\label{subsec:oracle-trace}
We replay 2,893 requests from 5 one-hour BurstGPT slices~\cite{burstgpt} on an H100 with BF16 Qwen3-30B-A3B.
For each request, we select a WikiText~\cite{wikitext} prompt with the same input token count and generate the recorded number of output tokens.
Requests arriving in each 45\,s window are batched and started together.
For the heavy-traffic slices on D235 and D330, we assume requests are split across 8 GPUs as in data-parallel serving~\cite{llumnix,vllm-data-parallel}.
We set a 500\,MB expert cache.

\begin{table}[t]
\par\noindent\begin{minipage}{\columnwidth}
\centering\footnotesize
\setlength{\tabcolsep}{0.5pt}\renewcommand{\arraystretch}{0.94}
\makeatletter\def\@captype{table}\makeatother
\caption{Latency and GPU energy reduction (\%) over measured hours.}
\label{tab:oracle-hour}
\vspace{-6pt}
\begin{tabular*}{\columnwidth}{@{\extracolsep{\fill}}lrrrrrrrrrrrr@{}}\hline
 & & & & & \multicolumn{2}{c}{TTFT} & \multicolumn{2}{c}{TPOT} & \multicolumn{2}{c}{E2E} & \multicolumn{2}{c}{Energy} \\
\cline{6-7}\cline{8-9}\cline{10-11}\cline{12-13}
Day & D/H & DP & $N$ & $B$ & Mean & p99 & Mean & p99 & Mean & p99 & Service & Total \\\hline
D235 & 85/92 & 8 & 749 & 9.4 & 15.3 & 28.9 & 33.9 & 29.9 & 30.9 & 31.7 & 33.4 & 3.3 \\
D270 & 98/66 & 1 & 696 & 8.7 & 28.0 & 28.8 & 40.2 & 31.6 & 37.5 & 36.9 & 38.2 & 11.9$^{\dagger}$ \\
D271 & 99/63 & 1 & 575 & 7.2 & 29.4 & 29.2 & 39.9 & 39.8 & 36.6 & 37.7 & 37.6 & 10.4 \\
D325 & 77/51 & 1 & 293 & 4.2 & 29.4 & 29.5 & 35.2 & 33.6 & 33.6 & 37.3 & 33.2 & 12.5 \\
D330 & 67/88 & 8 & 580 & 7.2 & 29.4 & 29.4 & 37.5 & 30.6 & 36.0 & 37.4 & 36.7 & 10.5 \\
\hline\end{tabular*}
\par\vskip2pt\raggedright\scriptsize
D/H: native daily/hourly percentiles (110 days/2,640 hours); $N$: requests;
$B$: mean occupied batch. p99: request quantile.
Service: GPU energy while serving; Total: 45\,s energy including idle.
$\dagger$: Total omits two spill windows; all latencies retained.
\end{minipage}\par\vskip4pt
\vspace{-18pt}

\end{table}

\Cref{tab:oracle-hour} gives mean and p99 reductions over each hour.
Mean \ac{TTFT}, \ac{TPOT} and \ac{E2E} fall by 15.3\%--29.4\%, 33.9\%--40.2\% and 30.9\%--37.5\%, respectively.
NVML measures baseline GPU energy.
At fixed mean active power, estimated serving energy falls 33.2\%--38.2\% (3.3\%--12.5\% if including idle).

\begin{figure}[t]
  \centering
  \includegraphics[width=\columnwidth]{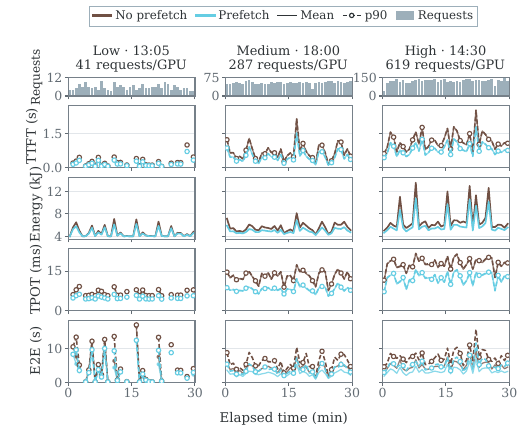}
    \vspace{-24pt}
  \caption{D330 under low, medium and high traffic, showing 1 of 8
  GPU replicas.
  Solid and dashed curves show the request mean and p90,
  respectively. Energy is the total per window including idle.
  Gaps mark empty periods.}
  \label{fig:oracle-traces}
  \vspace{-16pt}
\end{figure}

Even within D330, traffic varies substantially.
\Cref{fig:oracle-traces} keeps the same GPU replicas across all three periods.
Under heavy load, prefetching reduces mean \ac{TTFT}, \ac{TPOT} and \ac{E2E} by 29.6\%, 30.1\% and 29.9\%, respectively.
The corresponding p90 reductions are 29.6\%, 27.8\% and 28.6\%, showing that the benefit extends beyond the mean.
Under light traffic, mean \ac{TTFT}, \ac{TPOT} and \ac{E2E} reductions range from 26.3\% to 28.7\%.
Medium traffic gives the largest relative mean \ac{TPOT} and \ac{E2E} gains, at 38.1\% and 36.4\%, so relative latency gains do not increase monotonically with load.
Total energy savings grow with load from 3.6\% to 12.9\%.

\section{Conclusion}
\label{sec:conclusion}


ExpertFetch integrates expert prediction, prefetch control, and deterministic
caching in a unit beside GPU L2. Our compact SEP predictors achieve 85.5\%
recall with only about 1M parameters and the single-shot variant delivers an
estimated 92$\times$ matrix speedup over ProMoE. Our prefetching algorithms yields about 20\% more net time savings
than prior baselines. On H100, BurstGPT projections~\cite{burstgpt} show up
to 40.2\% lower time per decoded token and \ac{E2E} latency reductions of
29.9\% and 26.3\% under heavy and light traffic, respectively, translating
to approximately 7,600 and 6,000 user-hours saved annually, all within
a $14.7$~mm$^2$ footprint.

\bibliographystyle{IEEEtranBST2/IEEEtran}
\bibliography{expertfetch_references}
\end{document}